\documentclass[journal=nalefd,manuscript=letter]{achemso}
\usepackage[version=4]{mhchem}
\usepackage[T1]{fontenc}
\usepackage{textgreek}
\usepackage{amssymb}
\usepackage{xcolor}
\usepackage{epstopdf}
\usepackage{booktabs}
\DeclareGraphicsExtensions{.png,.pdf}

\setkeys{acs}{doi = true}

\author{Carlo Höhmann}
\affiliation[University of Hamburg]
{University of Hamburg, Institute of Physical Chemistry, Grindelallee 117, 20146 Hamburg, Germany}
\altaffiliation{Contributed equally to this work}
\author{Moritz Wehrmeister}
\affiliation[University of Hamburg]
{University of Hamburg, Institute of Physical Chemistry, Grindelallee 117, 20146 Hamburg, Germany} 
\altaffiliation{Contributed equally to this work}
\author{Daniel Lengle}
\affiliation[University of Hamburg]
{University of Hamburg, Institute of Physical Chemistry, Grindelallee 117, 20146 Hamburg, Germany}
\alsoaffiliation[The Hamburg Center for Ultrafast Imaging]
{The Hamburg Center for Ultrafast Imaging, 22761 Hamburg, Germany}
\altaffiliation{Contributed equally to this work}
\altaffiliation{Contributed equally to this work}
\author{Christian Strelow}
\affiliation[University of Hamburg]
{University of Hamburg, Institute of Physical Chemistry, Grindelallee 117, 20146 Hamburg, Germany}

\author{Alf Mews}
\email{alf.mews@uni-hamburg.de}
\affiliation[University of Hamburg]
{University of Hamburg, Institute of Physical Chemistry, Grindelallee 117, 20146 Hamburg, Germany}
\alsoaffiliation[The Hamburg Center for Ultrafast Imaging]
{The Hamburg Center for Ultrafast Imaging, 22761 Hamburg, Germany}
\author{Tobias Kipp}
\email{tobias.kipp@uni-hamburg.de}
\affiliation[University of Hamburg]
{University of Hamburg, Institute of Physical Chemistry, Grindelallee 117, 20146 Hamburg, Germany}

\title{Combined surface-potential mapping and photocurrent microscopy with finite-element simulations reveal key electronic properties of CdS nanowires}


\DeclareCaptionFormat{red}{\color{red}#1#2#3}
 
\newcommand\hl[1]{%
  \bgroup
  \hskip0pt\color{red!}%
  #1%
  \egroup
}

\begin{document}

\begin{tocentry}
    \includegraphics[width=8.25cm]{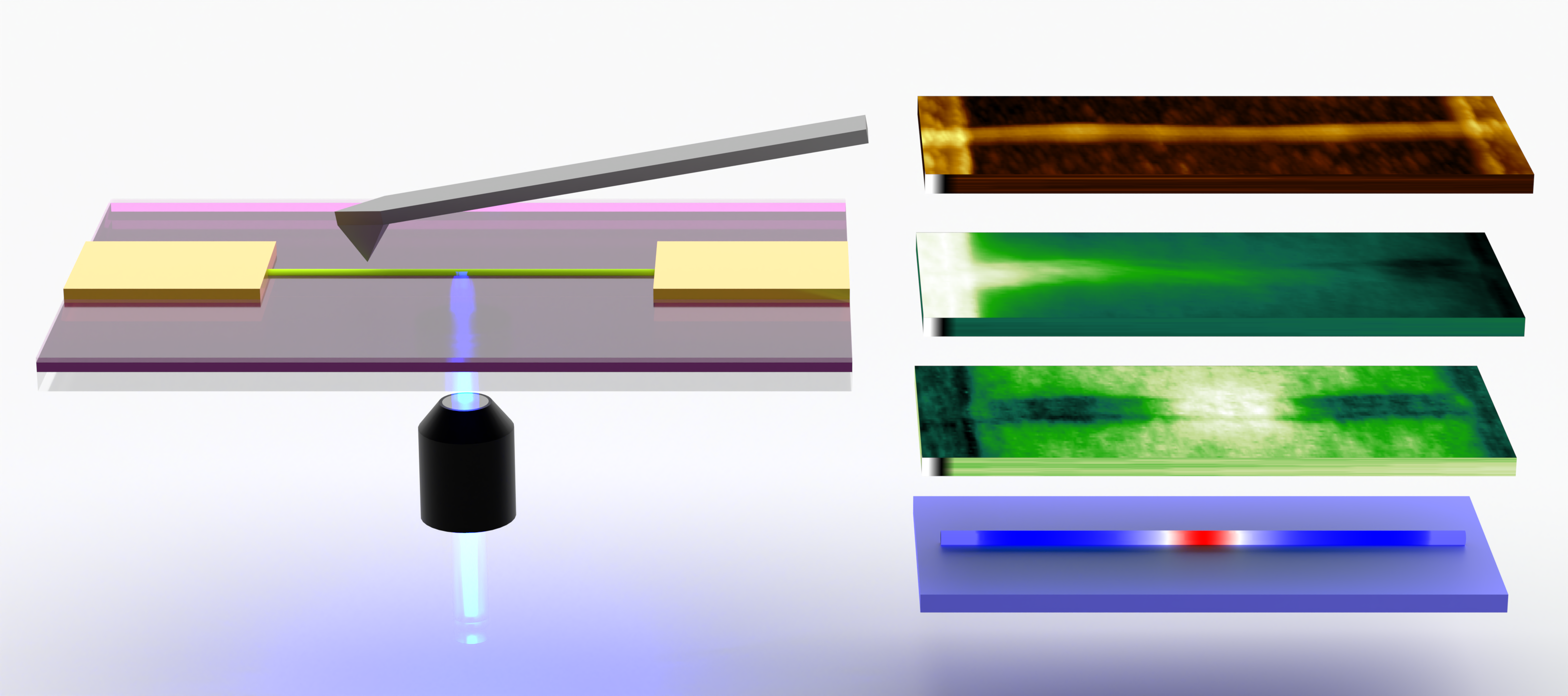}
\end{tocentry}

\begin{abstract}
We present a combined experimental and simulation-based approach to extract intrinsic charge-transport parameters of individual CdS nanowire devices. A Kelvin-probe force microscope interfaced with a laser-scanning microscope enables surface-potential mapping of the optoelectronic device under local laser illumination.  By combining these measurements with photocurrent microscopy and finite-element modeling, we obtain a unique and self-consistent set of device parameters. Our analysis of the nanowire device shows that only a small fraction of donor electrons remains mobile in the nanowire, while hole transport is negligible and recombination is weak. The model reproduces measurements at different illumination positions and source-drain voltages and provides a detailed picture of the local band structure and carrier redistribution. More generally, this methodology offers a quantitative framework for studying charge transport and recombination in nanoscale semiconductor devices. 
\end{abstract}


\section{Main Text} 

Standard electrical characterization techniques, such as conventional transport measurements, often are not sufficient to fully describe charge transport in photoexcited semiconductor nanostructures, such as nanowires (NWs) and nanosheets.
More sophisticated methods allow to gain electronic-device information with spatial resolution.
On the one hand, exploiting local optical excitation, scanning-photocurrent microscopy (SPCM)\cite{Balasubramanian2005,Kasirga2026}
has been used for example to investigate the mobility-lifetime product\cite{Gu2005, Gu2006, Gu2006a} and the role of drift and diffusion currents\cite{Dufaux2012} in CdS NWs, and to addressthe barrier heights at the metal/semiconductor interface in Si NW devices.\cite{Yoon2013} 
On the other hand, Kelvin probe force microscopy (KPFM), which images the local electrostatic surface potential,\cite{Wagner2015, Zahmatkeshsaredorahi2025, Narvaez2009,Koren2011a,Koren2011,Nanayakkara2013,Bercu2013,Halpern2014,Halpern2015,Amit2016,Sun2017,Lee2018,Wagner2018,McKibbin2020}
has been used to image trapping centers\cite{Koren2011a}, to determine depletion zones\cite{Koren2011}, and to investigate the dopant distributions in Si NWs\cite{Amit2016}.
It has been used to investigate surface states and one-dimensional subbands of InAs-NW field-effect transistors \cite{Halpern2014,Halpern2015} and electrical conductivity and contact resistances have been determined\cite{Wagner2018}.
KPFM combined with conventional current-voltage (I-V) measurements were used to characterize ohmic and Schottky-behaving contacts of ZnO NWs.\cite{Bercu2013}
By combining KPFM with global illumination, the type of doping could be determined in non-contacted GaN NWs.\cite{Sun2017} Furthermore, light-induced electron transfer between plasmonic metal nanoparticles and organic-semiconductor NWs has been investigated. \cite{Lee2018} To date, reports on KPFM under local illumination have been scarce. Most notably, a recent study reported KPFM on locally illuminated extended organic films, in which photovoltage images were analyzed to determine the broadening of local optical excitation.\cite{Fabbri2025} 

Both, SPCM and KPFM provide only complementary information on the nanodevice under investigation. The local photoexcitation in SPCM probes the spatial origin of the charge collection, but the data interpretation does not include local carrier concentrations nor internal electric fields due to charge carrier imbalances. KPFM gives access to the electrostatic potential profile and thus to the charge carrier distribution. Both methods alone do not yield direct information on carrier mobilities or recombination rates.

In this work, we show that combining KPFM with simultaneous laser-scanning microscopy enables surface-potential mapping under local illumination. We demonstrate that combining KPFM under local photoexcitation, photocurrent microscopy, and finite-element simulations provides a unique tool to quantitatively determine nanostructure-device parameters such as charge-carrier mobilities, concentrations, and recombination. We applied this tool to a model system of individual, contacted CdS NWs.
Our presented method establishes a comprehensive framework for extracting intrinsic transport parameters of nanostructure devices of different dimensionality (e.g., NWs or nanosheets) and material complexity (e.g., heterostructured or hybrid systems comprising different semiconductor or metal-semiconductor material combinations).

The samples under investigation are CdS NWs synthesized by a solvothermal method \cite{Dufaux2010}
exhibiting typical diameters of 40~nm and lengths of several micrometers. Single NWs were deposited onto a substrate and contacted with metallic leads via optical lithography and physical vapor deposition. For an ohmic contact between the conducting leads and the NWs, indium was chosen as the contact metal.\cite{Lengle2025} 
A subsequent deposition of Au on top of the In traces, thereby avoiding contact between Au and NW, increased the conductivity and stability of the conducting paths.
As substrates, glass cover slides covered with indium-tin oxide (ITO) coated with 300~nm SiO$_2$ were used. Details on synthesis and fabrication can be found in the Supporting Information (SI).

\begin{figure}[t]
    \centering
    \includegraphics[width=16cm]{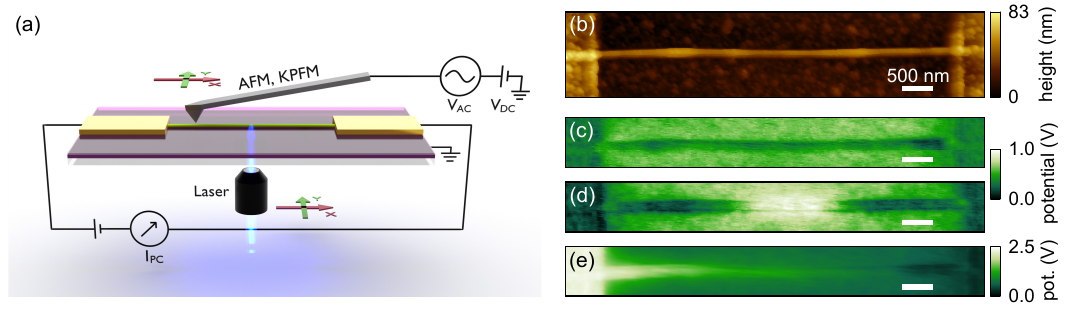}
    \caption{(a) Sketch of the experimental setup. (b) AFM-scanned topography image of a CdS NW with ohmic indium contacts. (c-e) KPFM scanned potential landscapes of the same NW (c) without illumination and no bias, (d) with local illumination at the center, and (e) without illumination and a positive bias applied at the source contact. Scanning-probe images analog to (b-d) of an uncontacted NW are shown in the SI.}
    \label{fig:KPFMimages}
\end{figure}

Figure \ref{fig:KPFMimages}a sketches the experimental setup, which combines a scanning force microscope with its probe approaching the sample from above, and an inverted optical microscope linked to an optical setup for scanning-laser excitation from below. Details on the experimental setup are given in the SI. The setup allows for recording I-V-curves with local, global, or without laser excitation. 
Atomic-force microscopy (AFM) is used to determine the topography of the sample. Sophisticated lock-in amplification techniques are used to enable heterodyne KPFM to measure the surface potential of the sample.
This can be done under local illumination, where the laser spot is set to a fixed position on the NW and KPFM is performed with the force probe scanning across the sample surface.

Figures \ref{fig:KPFMimages}b-e show scanning-probe images of one and the same contacted NW.
The AFM image (Figure \ref{fig:KPFMimages}b) reveals a NW diameter of about 34~nm  and a free space between the contacts of about 6~$\mu$m. 
Figure \ref{fig:KPFMimages}c shows a conventional KPFM image of the NW device, i.e., without illumination and without an applied bias. 
It demonstrates that the surface potential along the free part of the NW is essentially constant. 
When locally illuminating the center of the NW, the KPFM image (Figure \ref{fig:KPFMimages}d) reveals a strongly enhanced surface potential at the position of excitation.
This is a consequence of a charge-carrier imbalance that occurs upon illumination caused by  
the higher electron mobility compared to the hole mobility.\cite{Schafer2011}
Figure \ref{fig:KPFMimages}e shows the KPFM image of the NW device measured without illumination but with a bias of +2~V applied to the source contact. The surface potential measured for the source contact is thus increased. It is decreasing along the NW in direction to the drain contact.

A more quantitative analysis of the surface potential can be conducted by evaluating cross sections of KPFM images along the NW.
\begin{figure}[t]
    \centering
    \includegraphics[width=8.5cm]{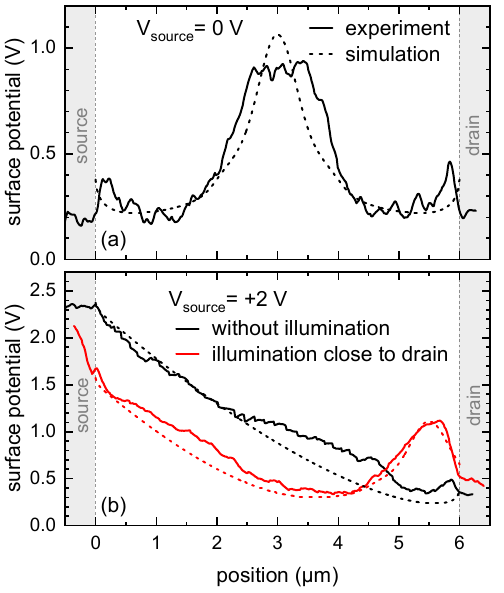}
    \caption{Line profiles of the surface potential along the NW. Solid lines represent experimental KPFM data, dashed lines are computed. (a) Center illumination without applied bias. (b) A positive bias of 2~V applied to the source contact, without (black lines) and with (red lines) illumination near the drain contact.}
    \label{fig:KPFMcrosssections}
\end{figure}
Figure \ref{fig:KPFMcrosssections}a shows surface-potential profiles along the NW when it is illuminated in the center without any applied bias. The solid line represents the cross‑section of the KPFM image shown in Figure \ref{fig:KPFMimages}d, while the dashed lines represents a modeled curve that will be explained later. 
As for the solid line, since KPFM measures the contact-potential difference between the sample and the probing tip, the surface potential is given with respect to the potential of the tip. 
At the illumination spot, the surface potential increases by about 0.8~V, caused by the local excess of photogenerated holes. In addition to this main feature, another effect appears near the metal–semiconductor interfaces: at both interfaces, the surface potential rises by about 0.2 -- 0.3~V when moving from the semiconductor region toward the metal contacts. This increase can be attributed to a negative space-charge region arising from electrons migrating from the metal to the semiconductor, in order to match the different Fermi levels across the interface. The potential difference thus can be assigned to the built-in potential $V_{bi}$ between semiconductor and metal.

The black solid line in Figure \ref{fig:KPFMcrosssections}b shows the measured surface-potential profile without illumination, with a bias of 2~V applied to the source contact. It represents the cross‑section of the KPFM image shown in Figure \ref{fig:KPFMimages}e. The measured surface potential difference between the two contacts agrees well with the applied voltage. The potential drops approximately linearly from source to drain, which is characteristic of a poorly conducting material positioned between two biased contacts.

The red solid line in Figure \ref{fig:KPFMcrosssections}b shows the measured surface-potential profile for the same 2~V bias, but now with the NW illuminated by a laser spot positioned close to the drain contact. The surface potential initially decreases approximately linearly between the source and drain contacts. At the illumination spot, however, the surface potential rises significantly, similar to the behavior observed in Figure \ref{fig:KPFMcrosssections}a.
The overall potential drop between the two contacts is slightly smaller than the applied 2~V. This indicates non-negligible contact resistances  when compared to the resistance of the illuminated NW.

\begin{figure}[t]
    \centering
    \includegraphics[width=8.5cm]{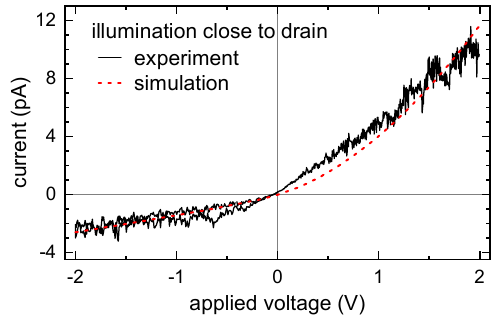}
    \caption{IV curve of the NW photoexcited near the drain contact. Experimental and simulated data are shown as solid black and dashed red lines, respectively.}
    \label{fig:IV}
\end{figure}

In addition to surface potential measurements, electrical transport measurements were carried out on the same NW device.
Without illumination, the currents occurring for voltages between -2~V and +2~V are below 0.2~pA. 
Significant currents only appear under laser illumination.  
Figure \ref{fig:IV} shows an I-V curve recorded under local laser illumination close to the drain contact (black solid line). The curve exhibits an asymmetric shape, with a steeper slope for positive voltages than for negative voltages.
The asymmetry is a consequence of the spatially asymmetric photo-excitation of charge carriers close to one contact. Diffusion, drift, and recombination will take place for photoexcited electrons and holes, which eventually leads to a spatially varying resistance profile along the NW that depends on the external voltage. Consequently, different resistances for different applied voltages express themselves in different slopes in the I-V curve.

Even though it is possible to qualitatively explain both the measured surface‑potential data and the current–voltage characteristics with and without local illumination, a quantitative model of the device is highly desirable. Such a model can provide specific values for physical properties that would otherwise be inaccessible.

We performed simulations using the software COMSOL Multiphysics. Details on the simulation procedure can be found in the SI. Briefly, we modeled the NW as a semiconductor cylinder with its lateral surface surrounded by metal contacts at both ends (see Figure S2). The fixed input parameters used during the simulations were the diameter of the NW, the length of the NW between the contacts, the CdS bandgap energy, electron affinity, relative permittivity, the effective densities of states for the conduction and valence bands, the built-in potential arising between contact material and NW, the diameter of the excitation-laser spot, and the absorbed photon flux. These parameters were either determined by our experiment or are known from literature. Details on their assessment and their values are provided in the SI (see Table S1).

Parameters that cannot be measured directly but should be determined through simulations are the electron and hole mobilities ($\mu_e$ and $\mu_h$), the effective donator concentration ($N_\mathrm{d,eff}$) and the direct electron-hole recombination factor ($C$).
For that, we assumed reasonable initial values for these parameters (see SI, in particular Table S2) and developed an iterative optimization procedure to find a unique set of values best describing the experimental results.
The optimization procedure consists of two steps: first, two parameters are optimized to reproduce a surface-potential profile measured under local illumination; second, two parameters are optimized to reproduce a current–voltage characteristic obtained under local illumination.

For the fitting of a surface-potential profile, we used the data shown in Figure \ref{fig:KPFMcrosssections}a, measured for zero voltage and local illumination in the center of the NW. 
We found that the main feature of the profile --- the potential peak at the illuminated position --- is almost exclusively dependent on the values of the recombination factor $C$ and the hole mobility $\mu_h$. Decreasing $C$ increases the net positive charge and, consequently, the surface potential peak, provided that the hole mobility is lower than the electron mobility. 
Decreasing $\mu_h$ reduces the diffusion length of photogenerated holes and, consequently, causes a spatial contraction of the potential peak.
The second feature of the profile --- the elevated surface potential in vicinity of the contacts --- can be captured by the simulation when the built-in potential $V_{bi}$ as measured by KPFM is taken into account.
Evaluating the difference in potential between the maxima at the contacts and the minima along the NW, one can estimate $V_{bi}$ to be between 0.20~V and 0.30~V. 
In the following, a value of $V_{bi}=0.25$~V is assumed. The impact of different values for $V_{bi}$ on the fitting results will be discussed in the SI.

The detailed fitting procedure for the surface-potential profile, including coarse variations of $\mu_h$ and $C$ followed by a numerical optimization process, is described in the SI (see Figure S3). This procedure ultimately yields values of  $\mu_h =7.69\cdot 10^{-11}$~cm$^2$V$^{-1}$s$^{-1}$ and $C=1.45\cdot10^{-17}$~cm$^3$s$^{-1}$.
The dashed line in Figure \ref{fig:KPFMcrosssections}a represents the corresponding surface-potential profiles, revealing good agreement with the experimental data.

For the fitting of a current-voltage characteristic, we used the data shown in Figure \ref{fig:IV}, measured under local illumination close to the drain contact. It is the asymmetry of this curve, which is not present for center illumination, that allows to determine the two missing parameters $\mu_e$ and $N_\mathrm{d,eff}$.
We found that 
I-V curves with shapes similar to the measured one can only be reached when an ideal ohmic contact with no band-bending between the metallic electrode and the NW is assumed. At first glance, this contradicts the KPFM measurements, in which a built-in potential larger than 0.2~V was determined. 
However, the contradiction is resolved when interface states at the semiconductor surface are assumed,\cite{Sze2006} as is discussed in the SI. 
The effects of different built-in potentials, which form at the metal-semiconductor area contact, are also discussed in the SI (see Figure S5).

When ideal ohmic contacts with flat bands are implemented in the simulations, the I-V characteristics can be accurately reproduced by adjusting the values of the effective doping concentration $N_\mathrm{d,eff}$ and the electron mobility $\mu_e$. 
This reflects the fact that the device current is governed by the majority charge carriers.
$N_\mathrm{d,eff}$ effectively determines the ratio of slopes of the I-V curve for positive and negative voltages.  
With increasing $N_\mathrm{d,eff}$, both slopes become steeper and gradually approach each other. Very high values of $N_\mathrm{d,eff}$ result in an almost linear I-V characteristic, similar to that of a conventional ohmic resistor. The mobility $\mu_e$ acts as an overall scaling factor for the current: higher mobility leads to higher current levels.  
Details of the fitting procedure of the I-V profile, including coarse variations of $\mu_e$ and $N_\mathrm{d,eff}$ followed by a numerical optimization process, are described in the SI (see Figure S4).  
The optimization procedure yields values of $\mu_e=22.8 $~cm$^2$V$^{-1}$s$^{-1}$ and $N_\mathrm{d,eff}=9.66\cdot 10^{12}$~cm$^{-3}$.
The dashed line in Figure \ref{fig:IV} represents the simulated I-V curve, demonstrating a high degree of agreement with the measured data.

Repeating the surface‑potential fitting while using the newly obtained values of $\mu_e$ and $N_\mathrm{d,eff}$ as input parameters, rather than the initial ones, changes the resulting $\mu_h$ and $C$ by less than 0.3~\%.

It is worth noting that finding the correct values for the four different parameters is robust with respect to the choice of initial values. This is verified by the fact that three of the four parameters obtained through iteration strongly differ from their initial values. Only for $N_\mathrm{d,eff}$ some caution is required. It is possible to approximate the I-V characteristic using larger $N_\mathrm{d,eff}$ without the need of introducing a perfectly ohmic flat-band contact area. However, in that case, it is impossible to reproduce the surface-potential profile with its dip between the contact and the position of illumination. 
The exact choice of built-in potential $V_{bi}$ between the estimated values of 0.20~V and 0.30~V (see above) has some impact on $\mu_h$ and $C$ but only a minor impact on $\mu_e$ and $N_\mathrm{d,eff}$, as is discussed in the SI (see Table S3). There, it is also shown that the assumed value of 0.25 V overall yields the best visual agreement (see Figure S6).

The validity of the found values is tested by  using them to simulate other bias and illumination conditions and compare the results to the measurements. 
The dashed black line in Figure \ref{fig:KPFMcrosssections}b gives the simulation results for +2~V bias without illumination, revealing good congruence to the measurement.
The dashed red line in the same Figure represents the simulation for local illumination close to the drain contact for which a diminished voltage than the applied 2~V has been taken into account. Again, an excellent agreement with the measurements can be seen.
Further examples of bias and illumination conditions verifying our simulation results are given in the SI (see Figure S7).

In the following, we comment on the specific values of the parameters obtained through the interplay between experiment and simulation.
The effective doping concentration $N_\mathrm{d,eff}$ of about $1\cdot 10^{13}$~cm$^{-3}$ is much smaller than the typically reported CdS n-type doping levels of about $10^{16}$~cm$^{-3}$.\cite{Dufaux2012, Zhu2025} We conclude that the vast majority of electrons released by intrinsic n-type dopants within the NW are trapped on the NW surface and thus cannot easily contribute to a current in the case of an applied voltage. Such traps are assumed to be inadequately passivated surface Cd atoms.\cite{Utterback2020} Note that a doping concentration of $10^{16}$~cm$^{-3}$ would correspond to a number of about 50 electrons between the contacts. 

The electron mobility $\mu_e$ of $2.28\cdot 10^{1}$~cm$^2$V$^{-1}$s$^{-1}$ is four orders of magnitude larger than that measured in gate-voltage dependent transport measurements on similar NWs in slightly different devices.\cite{Lengle2025} One might speculate that the large mobility holds for photogenerated electrons that are efficiently kept away from the surface by above mentioned surface-trapped electrons from the intrinsic n-doping. However, the measured mobility is still one order of magnitude smaller than reported for bulk CdS.\cite{Hong2000,Sze2006}

The hole mobility $\mu_h$ of $7.7\cdot10^{-11}$~cm$^2$V$^{-1}$s$^{-1}$ is even two orders of magnitude smaller than values obtained by estimating the hole diffusion coefficient for CdS nanorods using transient absorption spectroscopy.\cite{Utterback2019} The generally very slow diffusion of holes in CdS nanorods has been attributed to a hopping of holes between traps states on the nanocrystal surface,\cite{Utterback2019, Utterback2020} and is confirmed by our results.

For the recombination factor, determined to be $1.45\cdot 10^{-17}$~cm$^3$s$^{-1}$, only few literature values exist, making a comparison difficult. For example, for GaAs, a recombination factor (also called bimolecular recombination coefficient) of $1.0\cdot 10^{-10}$~cm$^3$s$^{-1}$ has been reported.\cite{Zielinski1986} For indirect-bandgap semiconductors, smaller values are given, e.g., $1.1\cdot 10^{-14}$~cm$^3$s$^{-1}$ for Si.\cite{Gerlach1972} The ultra small value obtained in our work can be explained by a very weak overlap of the current-carrying electrons inside the NW and the holes hopping between trap states on the NW surface.

Now that the parameters relevant for the charge transport in the locally illuminated NW device have been determined, one can use them to gain a deeper physical understanding of the observed device operation. 

\begin{figure}
    \centering
    \includegraphics[width=8.5cm]{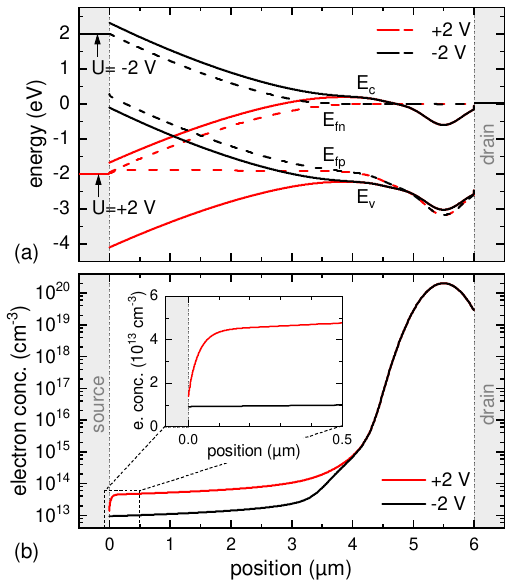}
    \caption{(a) Simulated energy-band diagram along the nanowire between the contacts under illumination close to the drain contact for positive (red) and negative (black) biases. The solid lines show conduction band edges ($E_C$) and valence band edges ($E_V$), the dashed lines represent electron and hole quasi-Fermi levels ($E_{fn}$, and $E_{fp}$, respectively). In the contact region, the corresponding metal Fermi levels are shown. (b) Electron concentration along the NW between the contacts under illumination close to the drain contact for positive (red) and negative (black) biases. The inset magnifies the concentration profiles close to the source contact. }
    \label{fig:BD}
\end{figure}

Figure \ref{fig:BD}a shows the conduction ($E_C$) and valence ($E_V$) band edge energies along the NW between the contacts calculated for local illumination close to the drain contact for both a negative (solid, black) and positive (solid, red) voltage ($\pm 2$~V) applied to the source contact. 
At the position of illumination, the conduction band as well as the valence band are essentially unaffected by the applied bias voltage and both show local minima. The voltage changes the band diagram only away from the excitation position, lifting or lowering the bands according to the bias applied to the source contact.
Photogeneration of electrons and holes lead to a splitting of the semiconductor Fermi level into quasi-Fermi levels, drawn as dashed lines in Figure~\ref{fig:BD}a.
At the position of photoexcitation, the electron quasi-Fermi level is located far above the conduction band edge energy, rendering the semiconductor locally degenerated and metal-like. Here, also the hole quasi-Fermi level lies within the valence band, indicating a high concentration of holes, as well. 
Away from the excitation spot, in direction to the source contact, both quasi-Fermi levels are located within the band gap.

The quasi-Fermi levels are directly linked to the electron and hole concentrations.
Figure~\ref{fig:BD}b shows the electron concentration between the metal contacts for both bias voltages $\pm 2$~V.
The concentrations reach the similar peak heights at the excitation spot and decrease on both sides due to drift, diffusion, and direct electron-hole recombination.
In direction to the source contact, the concentration is higher for the positive than for the negative voltage. A positive voltage applied to the source contact attracts electrons thus increasing their concentration.

The voltage-dependent electron concentration close to the source contact can qualitatively explain the diode-like shape of the I-V curve shown in Figure~\ref{fig:IV}.
The current at the source contact, which is the same as at the drain contact because of continuity, consists of drift and diffusion components for both electrons and holes. 
Both components are proportional to the mobility of the respective charge carrier. Since the hole mobility is about 12 orders of magnitude lower than the electron mobility, the hole contribution to the device current can be neglected.
For the electron-current components, the relevant quantities are the electric field and the electron concentration, both defining the drift current, and the gradient of the electron concentration, which determines the diffusion current. 
The absolute of the electric field at the source contact, which is the absolute of the gradient of energy bands shown in Figure~\ref{fig:BD}a, is similar for both discussed voltages $\pm 2$~V. The electron concentration close the contact is slightly larger for $+2$~V than for $-2$~V (by approx.\ a factor of 1.5, see inset of Figure~\ref{fig:BD}b). Consequently, the electron-drift current will be only slightly larger for positive as compared to negative voltages. The gradient of the electron concentration, however, is considerably larger for +2~V than for -2~V, as can be deduced from the inset in Figure~\ref{fig:BD}b. Consequently, the electron-diffusion current will be considerably larger for positive  as compared to negative voltages. It is this difference in diffusion current that explains the diode-like shape of the measured I-V curve.

It should be noted that the above description is only a qualitative approach; for a correct analysis, the current components perpendicular to the complete metal/semiconductor interface  must be considered, rather than just the one-dimensional picture between the contacts shown in Figure~\ref{fig:BD}.
Our three-dimensional modeling, however, allows us to evaluate the individual current contributions in full detail, as is described in the SI.

In summary, this work shows that a combined experimental and simulation-based approach can quantitatively reveal the intrinsic charge-transport properties of individual CdS nanowire devices. Measuring the surface potential along the NW and the current-voltage characteristic, both under local laser illumination, yields data sets that serve as objective functions in finite-element simulations. The triad of KPFM under local photoexcitation, photocurrent microscopy, and calculations determines a unique and self-consistent set of device parameters that cannot be extracted reliably from any single method alone.

Our analysis indicates that only a very small fraction of donor electrons remains mobile within the nanowire, yet these electrons exhibit comparatively high mobility along the nanowire. In contrast, hole transport is extremely slow and therefore contributes negligibly to the photocurrent. The recombination factor is also found to be low, consistent with the limited spatial overlap of electrons and holes diffusing near the nanowire surface. 

Once the device parameters are determined, it becomes possible to reproduce measurements taken under different illumination positions and source-drain voltages. Furthermore, the modeling yields a detailed physical picture, including the local band structure, the quasi-Fermi levels, and the illumination- and bias-dependent redistribution of charge carriers. 

It is worth noting that experimental SPCM results are very often directly linked to the local band structure, which is particularly shaped by band bending due to carrier depletion at the metal/semiconductor interface. Tilted bands represent a potential landscape in which photogenerated electrons and holes are assumed to dissociate and be accelerated, eventually giving rise to the photocurrent. While this approach may hold under small perturbations from light excitation and in structures with a large number of majority carriers, this is not the case for our NW device. Here, the photogenerated carriers do not act simply as a probe of the local electric field; instead, they significantly modify the electric fields inside the nanostructure and thereby strongly influence the local band structure.


\section{Acknowledgments}
We thank Teemu Hakkarainen and coworkers from Tampere University, Finland, for help with the substrate preparation.
This work was funded by the Deutsche Forschungsgemeinschaft
(DFG, German Research Foundation) via projects 510528670, 408076438, and via the Cluster of Excellence “Advanced Imaging of Matter“ of DFG – EXC 2056 – project ID 390715994.

\section{Supporting Information Available}
The Supporting Information is available free of charge: Nanowire synthesis; device fabrication; instrumentation;  scanning-force microscopy of an uncontacted nanowire; simulation parameters and their impact; three-dimensional model of the metal/semiconductor interface  (PDF)


\bibliography{TK} 

\end{document}